\documentclass[11pt,a4paper]{article}
\usepackage[utf8]{inputenc}
\usepackage{textcomp}
\DeclareUnicodeCharacter{0303}{\~{}}

\usepackage[T1]{fontenc}
\usepackage[utf8]{inputenc} 
\usepackage{graphicx}
\usepackage{amsmath,amssymb}
\usepackage{cite}
\usepackage[colorlinks=true,linkcolor=blue,citecolor=blue,urlcolor=blue]{hyperref}
\usepackage{orcidlink}
\usepackage{QCDEX2026}
\usepackage{float}

\restylefloat{table}

\usepackage{bbm}

\begin{document}

\noindent\includegraphics[width=0.4\textwidth]{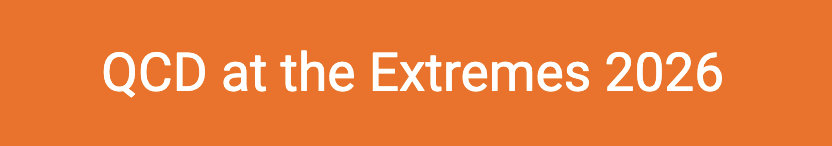}\par
\vspace{0.6em}
\begin{center}
  {\LARGE\bfseries Decays of the pseudoscalar charmonium state $\eta_c(1S)$ into glueballs and light mesons\par}
  \vspace{0.8em}
  {\large
    Walaa I. Eshraim\orcidlink{}\par}
  \vspace{0.5em}
  {\small Corresponding author: \href{mailto:weshraim7@gmail.com}{weshraim7@gmail.com}\par}
  \vspace{0.35em}
  {\small\itshape refereed by the conveners of QCDEX2026\par}
\end{center}
\vspace{0.5em}
\begin{abstract}
  We investigate the decays of the pseudoscalar charmonium state $\eta _{c}$ ($J^{PC} = 0^{-+}$) within the framework of a $U(4)_R \times U(4)_L$ symmetric linear sigma model featuring (pseudo-)scalar and (axial-)vector mesons. Specifically, we study OZI-suppressed $\eta_c$ decays into conventional mesons and a scalar glueball mixed with the scalar-isoscalar resonances \(f_0(1370)\), \(f_0(1500)\), and \(f_0(1710)\). We find that \(\eta _{c}\) decays into a pseudoscalar glueball via the channel \(\eta_c \rightarrow \pi\pi\widetilde{G}\), which is also computed. Moreover, we examine how the corresponding decay widths vary under different mixing scenarios between glueball and quark-antiquark states. Our calculated decay widths show reasonable agreement with available experimental data. Finally, we provide order of magnitude predictions for unmeasured states and decay channels that are relevant for the BESIII, Belle II, and LHCb experiments.
\end{abstract}


\section{Introduction}
The study of charmonium decays provides a unique laboratory for testing Quantum Chromodynamics (QCD) in the intermediate energy regime, bridging the gap between perturbative and non-perturbative dynamics \cite{Novikov:1977dq, Voloshin:2007dx, Brambilla:2010cs}. Below the open-charm threshold, the strong decays of charmonium states proceed via the annihilation of the charm-anticharm (\(c\bar{c}\)) pair into gluons, making them suppressed according to the Okubo-Zweig-Iizuka (OZI) rule. Because these OZI-suppressed transitions are mediated by intermediate gluonic configurations, they serve as an ideal environment for investigating gluonic degrees of freedom and searching for non-quark-antiquark (\(q\bar{q}\)) states, such as glueballs and hybrids.\\
Among the charmonium states below threshold, the ground state pseudoscalar meson \(\eta _{c}\) (\(J^{PC} = 0^{-+}\)) is of particular interest. Unlike the vector state \(J/\psi\), whose OZI-suppressed decays proceed predominantly through three-gluon annihilation, \(\eta _{c}\) decays primarily via two intermediate gluons. This two gluon mechanism enhances its coupling to flavor-singlet states and makes \(\eta_{c}\) decays a prime hunting ground for scalar (\(0^{++}\)) and pseudoscalar (\(0^{-+}\)) glueballs. In the scalar sector, lattice QCD calculations consistently predict the lightest glueball to lie in the mass range of \(1.5\)-\(1.8\text{ GeV}\) \cite{Brambilla:2010cs}. Experimentally, however, this region is populated by three well-established scalar-isoscalar resonances \(f_0(1370)\), \(f_0(1500)\), and \(f_0(1710)\), which are widely interpreted as mixed states arising from the superposition of the bare scalar glueball and the light quark \(q\bar{q}\) nonet. Similarly, lattice QCD predicts a pseudoscalar glueball at higher masses around \(2.3\)--\(2.6\text{ GeV}\) \cite{Morningstar:1999rf, Chen:2005mg}, a region accessible in radiative or hadronic charmonium transitions and currently under active scrutiny. To describe these decays systematically while respecting the underlying symmetries of QCD, effective chiral approaches have proven highly successful. In particular, the extended Linear Sigma Model (eLSM) with \(U(N_f)_R \times U(N_f)_L\) chiral symmetry incorporates scalar, pseudoscalar, vector, and axial-vector mesons, as well as the dilaton field representing the scalar glueball and the pseudoscalar glueball. Having been successfully applied to the vacuum properties of light mesons in the case of (\(N_f = 3\)) \cite{Parganlija:2012fy}, the extension of the eLSM to four flavors (\(N_f = 4\)) allows for the unified description of charmed mesons \cite{Eshraim:2013exr, Eshraim:2014vfa, Eshraim:2014eka} and charmonia within the same chiral framework \cite{Eshraim:2018jkt, Eshraim:2021hab}, the hybrid phenomenology \cite{Eshraim:2020ucw, Eshraim:2022fri}, the psudoscalar glueball and its first excited state \cite{Eshraim:2012jv, Eshraim:2016mds, Eshraim:2019sgr, Eshraim:2020zrs, Eshraim:2024sym}.\\
In this work, we investigate the OZI-suppressed decays of the \(\eta _{c}\) meson within the extended linear sigma model in the case of $N_f=4$. We compute the decay widths into scalar and pseudoscalar mesons, into a pseudoscalar glueball via the channel \(\eta_c \rightarrow \pi\pi\widetilde{G}\), and into channels involving the isoscalar-scalar states \(f_0(1370)\), \(f_0(1500)\), and \(f_0(1710)\). Furthermore, we analyze the sensitivity of these decay widths to different scalar glueball mixing scenarios proposed in the literature. Finally, we provide order of magnitude predictions for unmeasured channels that can be tested at ongoing such as BESIII, Belle II, and LHCb.

\section{The \texorpdfstring{$U(4)_r \times U(4)_l$}{U(4)r x U(4)l} LSM}\label{secII}

In Refs.\cite{Eshraim:2018jkt, Eshraim:2021hab}, the $U(4)_{L}\times U(4)_{R}$ linear sigma model with (pseudo)scalar and (axial-)vector mesons interacts with 
a scalar $G$ and a pseudoscalar glueball $\widetilde{G}$ and is presented as 
\begin{align}
\mathcal{L}  &
=\mathcal{L}_{dil}+\mathrm{Tr}[(D^{\mu}\Phi)^{\dagger}(D^{\mu
}\Phi)]-m_{0}^{2}\left(  \frac{G}{G_{0}}\right)  ^{2}\mathrm{Tr}(\Phi^{\dagger}%
\Phi)
-\lambda_{1}^S[\mathrm{Tr}((\mathbbm{1}-\mathbb{P}_C)\Phi^{\dagger}(\mathbbm{1}-\mathbb{P}_C)\Phi)]^{2}\nonumber\\
&-\lambda_{1}^C[\mathrm{Tr}(\Phi^{\dagger}\Phi)]^{2}
\nonumber
 -\lambda_{2}\mathrm{Tr}(\Phi^{\dagger}\Phi)^{2} +\mathrm{Tr}\left\{  \left[  \left(  \frac{G}{G_{0}}\right)
^{2}\frac {m_{1}^{2}}{2}+\Delta\right]  \left[
(L^{\mu})^{2}+(R^{\mu})^{2}\right] \right\}-2\,\mathrm{Tr}[\varepsilon
\Phi^{\dagger}\Phi]\nonumber\\
&-\frac{1}{4}\mathrm{Tr}[(L^{\mu\nu})^{2}+(R^{\mu\nu})^{2}]
+\mathrm{Tr}[H(\Phi+\Phi^{\dagger})]+c(det\Phi-det\Phi^{\dagger})^{2}+i\tilde{c}\,\tilde{G}\left(
\text{\textrm{det}}\Phi-\text{\textrm{det}}\Phi^{\dag}\right)\nonumber\\
& -\delta \widetilde{c}(det\Phi-det\Phi^{\dagger})^{2}\mathrm{Tr}(\mathbb{P}_C\Phi^{\dagger}\mathbb{P}_C\Phi)
+\frac{h_{1}^S}{2}\mathrm{Tr}[(\mathbbm{1}-\mathbb{P}_C)\Phi^{\dagger}(\mathbbm{1}-\mathbb{P}_C)\Phi]\mathrm{Tr}[(L^{\mu})^{2}+(R^{\mu})^{2}]\nonumber\\
&
+\frac{h_{1}^C}{2}\mathrm{Tr}(\Phi^{\dagger}\Phi)\mathrm{Tr}[(L^{\mu})^{2}+(R^{\mu})^{2}] +h_{2}\mathrm{Tr}[(\Phi R^{\mu})^{2}+(L^{\mu}\Phi)^{2}] +2h_{3}%
\mathrm{Tr}(\Phi R_{\mu}\Phi^{\dagger}L^{\mu})\nonumber\\
&
+i\frac{g_{2}}{2}\{\mathrm{Tr}(L_{\mu\nu}[L^{\mu},L^{\nu}])+\mathrm{Tr}(R_{\mu\nu}[R^{\mu},R^{\nu}])\}+...\text{ ,} \label{Lagc}%
\end{align}
where 
$D^\mu\Phi\equiv\partial^\mu\Phi-ig_1 (L^\mu \Phi-\Phi R^\mu)$ is the covariant derivative; 
$L^{\mu\nu}\equiv \partial^\mu L^\nu -\partial^\nu L^\mu$, and $R^{\mu\nu}\equiv\partial^\mu R^\nu -\partial^\nu R^\mu$ 
are the left-handed and right-handed field strength tensors. The extended linear sigma model (eLSM) has
dilatation invariance and invariance under the discrete symmetries $C$ and $P$ additional to chiral symmetry \cite{Eshraim:2013exr, Eshraim:2014eka, Eshraim:2015cia}.\\
In the case of $N_f=4$ quark flavours the field $\Phi$ represents the (pseudo)scalar multiplets as
\begin{equation}\label{4.1}
\Phi=\frac{1}{\sqrt{2}}
\left(%
\begin{array}{cccc}
  \frac{(\sigma_{N}+a^0_{0})+i(\eta_N +\pi^0)}{\sqrt{2}} & a^{+}_{0}+i \pi^{+} & K^{*+}_{0}+iK^{+} & D^{*0}_0+iD^0 \\
  a^{-}_{0}+i \pi^{-} & \frac{(\sigma_{N}-a^0_{0})+i(\eta_N -\pi^0)}{\sqrt{2}} & K^{*0}_{0}+iK^{0} & D^{*-}_0+iD^{-} \\
  K^{*-}_{0}+iK^{-} & \overline{K}^{*0}_{0}+i\overline{K}^{0} & \sigma_{S}+i\eta_{S} & D^{*-}_{S0}+iD^{-}_S\\
  \overline{D}^{*0}_0+i\overline{D}^0 & D^{*+}_0+iD^{+} & D^{*+}_{S0}+iD^{+}_S & \chi_{C0}+i\eta_C\\
\end{array}%
\right),
\end{equation}
which transforms 
as $\Phi\rightarrow U_{L}\Phi U_{R}^{\dagger}$ under $U_{L}(4)\times U_{R}(4)$ chiral
transformations, 
with $\Phi(t,\vec{x})\rightarrow\Phi^{\dagger}(t,-\vec{x})$ under parity transformations,
and $\Phi\rightarrow\Phi^{\dagger}$ under charge conjugation. 
The determinant of $\Phi$ is invariant under $SU(4)_{L} \times SU(4)_{R}$, but not under $U(1)_{A}$ \cite{Eshraim:2014eka, Eshraim:2018jkt}. The scalar and pseudoscalar fields are assigned to physical states \cite{Eshraim:2014eka} as follows: (i) In the scalar sector, \(\vec{a}_{0}\) and \(\vec{K}^\ast_0\) correspond to the physical resonances \(a_0(1450)\) and \(K^\ast_0(1430)\), respectively. In the heavy-flavor scalar sectors, \(D^\ast_0\) and \(D^\ast_{S0}\) are identified with \(D^\ast_0(2400)\) and \(D^\ast_{S0}(2317)\), respectively. The charmonia field \(\chi _{C0}\) with the charmonia resonance \(\chi_{c0}(1P)\). (ii) In the pseudoscalar sector, the fields \(\vec{\pi }\) and \(\vec{K}\) correspond to the physical pion isotriplet and kaon isodoublet, respectively. Finally, the physical \(\eta \) and \(\eta ^{\prime }\) mesons arise from the mixing of the bare nonstrange state \(\eta_{N} \equiv\left\vert \bar{u}u+\bar{d}d\right\rangle /\sqrt{2}\) and strange state \(\eta_{S} \equiv\left\vert \bar{s}s\right\rangle,\) governed by the mixing angle \(\varphi\simeq-44.6^{\circ}.\). However, the pseudoscalar charm sector contains $D$ resonances, the open strange-charmed $D_s$ states, and the charm-anticharm state $\eta_c(1S)$.\\
The left- and right-handed (axial)vector multiplets $L^\mu$ and $R^\mu$ 
containing the vector and axial-vector degrees of freedom \cite{Eshraim:2014eka, Eshraim:2018jkt} as 
\begin{equation}\label{4.2}
L^\mu=\frac{1}{\sqrt{2}}
\left(%
\begin{array}{cccc}
  \frac{\omega_N+\rho^{0}}{\sqrt{2}}+ \frac{f_{1N}+a_1^{0}}{\sqrt{2}} & \rho^{+}+a^{+}_1 & K^{*+}+K^{+}_1 & D^{*0}+D^{0}_1 \\
  \rho^{-}+ a^{-}_1 &  \frac{\omega_N-\rho^{0}}{\sqrt{2}}+ \frac{f_{1N}-a_1^{0}}{\sqrt{2}} & K^{*0}+K^{0}_1 & D^{*-}+D^{-}_1 \\
  K^{*-}+K^{-}_1 & \overline{K}^{*0}+\overline{K}^{0}_1 & \omega_{S}+f_{1S} & D^{*-}_{S}+D^{-}_{S1}\\
  \overline{D}^{*0}+\overline{D}^{0}_1 & D^{*+}+D^{+}_1 & D^{*+}_{S}+D^{+}_{S1} & J/\psi+\chi_{C1}\\
\end{array}%
\right)^\mu\,,
\end{equation}
$$\\$$
\begin{equation}\label{5}
R^\mu=\frac{1}{\sqrt{2}}
\left(%
\begin{array}{cccc}
  \frac{\omega_N+\rho^{0}}{\sqrt{2}}- \frac{f_{1N}+a_1^{0}}{\sqrt{2}} & \rho^{+}-a^{+}_1 & K^{*+}-K^{+}_1 & D^{*0}-D^{0}_1 \\
  \rho^{-}- a^{-}_1 &  \frac{\omega_N-\rho^{0}}{\sqrt{2}}-\frac{f_{1N}-a_1^{0}}{\sqrt{2}} & K^{*0}-K^{0}_1 & D^{*-}-D^{-}_1 \\
  K^{*-}-K^{-}_1 & \overline{K}^{*0}-\overline{K}^{0}_1 & \omega_{S}-f_{1S} & D^{*-}_{S}-D^{-}_{S1}\\
  \overline{D}^{*0}-\overline{D}^{0}_1 & D^{*+}-D^{+}_1 & D^{*+}_{S}-D^{+}_{S1} & J/\psi-\chi_{C1}\\
\end{array}%
\right)^\mu\,,
\end{equation}
which transform as $L^{\mu}\rightarrow U_{L} L^{\mu}U_{L}^{\dag}$ and $R^{\mu}\rightarrow U_{R}L^{\mu}U_{R}^{\dag}$ 
under chiral transformations. Based on these transformation properties of $\Phi,\, L^\mu$, and $R^\mu$, the chirally invariant Lagrangian (\ref{Lagc}) is built \cite{Eshraim:2013exr, Eshraim:2014eka, Eshraim:2018jkt}. The terms involving the matrices $H$, $\epsilon$ and $\Delta$ correspond to explicit breaking of the dilaton and chiral symmetry due to non-zero current quark masses. These various fields are connected to experimental observables by assigning the vector and axial-vector fields to physical states as follows: (i) In the vector sector the iso-triplet fields $\vec{\rho}$, the kaon states $\vec{K}^\ast$, and the
isoscalar states $\omega_N$ and $\omega_S$ correspond to the
$\rho(770)$, $K^\ast(892)$, $\omega$, and $\phi$ mesons,
respectively. The charm sectors
$D^{\ast0,\overline{0},\pm}$, $D_S^{\ast\pm}$, and the charmonium
state $J/\psi$ correspond to the open-charm sectors
$D^\ast(2007)^0,\, D^\ast(2010)^\pm,\,$ $D^{\ast\pm}_s$ (with
mass$= 2112.3\pm0.5$ MeV), and $J/\psi(1S)$,
respectively. (ii) In the axial-vector sector, the iso-triplet \(\vec{a}_{1}\), the kaon isodoublet \(\vec{K}_{1}\), the isoscalar fields \(f_{1,N}\) and \(f_{1,S}\), the open-charm states $\vec{D}_1$ and the
strange-charmed doublet $\vec{D}^{\pm}_{S1}$ are assigned to
$a_1(1260),\,K_1(1270),$ or $K_1(1400)$ mesons, $f_1(1285),\,
f_1(1420),$ $D_1(2420)^{0,\pm},$ and $D_{S1}(2536)^{\pm}$,
respectively. The charm-anticharm field $\chi_{C,1}$
represents the ground-state charmonium resonance $\chi_{c,1}(1P)$.\\
To implement spontaneous symmetry breaking, one has to shift the scalar-isoscalar fields $G,\sigma_{N},\,\sigma_{S},$ and $\chi_{C0}$ by their vacuum
expectation values $G_{0},\,\phi_{N},\,\phi_{S},$ and $\phi_{C}$
\cite{Eshraim:2015cia} as
\begin{align}
G\rightarrow
G+G_{0},\,\,\,\sigma_N\rightarrow\sigma_N+\phi_N\,,\,\,\,\,\,\nonumber\\
\sigma_S\rightarrow\sigma_S+\phi_S\;,\,\,\,
\chi_{C0}\rightarrow\chi_{C0}+\phi_C\;.
\end{align}
In accordance with the full effective chiral Lagrangian of the extended Linear Sigma Model, the axial-vector fields are likewise shifted, which redefines the pseudoscalar wave functions as shown in Refs.\cite{Eshraim:2018jkt, Eshraim:2014eka}.
\begin{align}
&\pi^{\pm,0}\rightarrow
Z_{\pi}\pi^{\pm,0},\,\,\,\,\,\,\,\,\,\,\,\,\,\,\,\,\,\,\,\,\,\,\,\,\,\,\,\,\,\,\,\,\,\,\,\,\,\,\,\,\,\,\,\,K^{\pm,0,\bar{0}}\rightarrow
Z_{K}K^{\pm,0,\bar{0}}\text{ },\nonumber\\
&\eta_{N/S/C}\rightarrow Z_{\eta_{N}
/\eta_{S}/\eta_{C}}\eta_{N/S/C},\,\,\,\,\,\,\,\,\,\,{K^{\star}_0}^{\pm,0,\bar{0}}\rightarrow
Z_{K^{\star}}{K^{\star}_0}^{\pm,0,\bar{0}}\,,\label{rensns}\\
&D^{\pm,0,\bar{0}}\rightarrow
Z_{D}D^{\pm,0,\bar{0}},\,\,\,\,\,\,\,\,\,\,\,\,\,\,\,\,\,\,\,\,\,\,\,\,\,\,\,\,\,\,\,\,D^{*\pm}_{0}\rightarrow
Z_{D^{*}_{0}}D^{*\pm}_{0}\>,\nonumber\\
&D_{0}^{\ast0,\bar{0}}\rightarrow Z_{D_{0}^{\ast0}}D_{0}^{\ast0,\bar{0}}%
,\,\,\,\,\,\,\,\,\,\,\,\,\,\,\,\,\,\,\,\,\,\,\,\,\,\,\,\,\,\,\,\,D_{S0}^{\ast\pm}\rightarrow
Z_{D_{S0}^{\ast}}D_{S0}^{\ast\pm
}\text{ ,}\label{renc}%
\end{align}
The renormalization constants of the corresponding
wave functions are $Z_i$. Note that the details of the parameter fit and the resulting parameter values are presented in Ref.~\cite{Eshraim:2018jkt}.

\section[Decays of eta\_c]{Decays of $\eta_c$}
\label{sec:model}
The decay widths of the pseudoscalar charmonium state $\eta_c (1P)$ into scalar and pseudoscalar mesons \cite{Eshraim:2018jkt} are given in tables \ref{eta1}. Based on the results of the fitting procedure, predictions in this sector are likewise expected to be accurate only at the order of magnitude level. For the decays of \(\eta _{c}\) into isoscalar scalar and pseudoscalar states shown in Table~\ref{eta2} (with details presented in Ref.~\cite{Eshraim:2018jkt}), we observe a strong sensitivity to the mixing matrix in certain channels, whereas others remain largely insensitive. Consequently, these estimates can serve as a useful order of magnitude guidance for data analyzes in future experiments.

\begin{table}[H]
\centering
\begin{tabular}
[c]{|c|c|c|} \hline Decay Channel &  Theoretical result [MeV] \\
\hline $\Gamma_{\eta_{c}\rightarrow\overline{K}^{*}_0K}$   	&0.010$\pm$0.006  	 \\
\hline $\Gamma_{\eta_{c}\rightarrow a_0\pi}$      			&0.010 $\pm$0.007  	 \\
\hline $\Gamma_{\eta_{c}\rightarrow \eta \eta \eta}$   		& 0.054$\pm$0.015  	 \\
\hline $\Gamma_{\eta_{c}\rightarrow \eta' \eta' \eta'}$     & 0.0024$\pm$0.0032  	 \\
\hline $\Gamma_{\eta_{c}\rightarrow \eta' \eta' \eta}$    	& 0.0036$\pm$0.0039  	 \\
\hline $\Gamma_{\eta_{c}\rightarrow \eta' K K}$      		& 0.43$\pm$0.04 	\\
\hline
\end{tabular}\\
\caption{The partial decay widths of $\eta_{c}$ into two and three mesons.}\label{eta1}
\end{table}
\begin{table}[H]
\centering
\begin{tabular}
[c]{|c|c|c|c|c|c|c|} \hline Decay Channel &   $U_1$ (Ref.~\cite{Janowski:2014ppa})  
& $U_2$ (Ref.~\cite{Close:2005vf}) & $U_3$ (Ref.~\cite{Zhao:2007ze})& $U_4$ (Ref.~\cite{Zhao:2007ze}) 
& $U_5$ (Ref.~\cite{Zhao:2007ze})\\
\hline $\Gamma_{\eta_{c}\rightarrow f_0(1370) \eta}$  &$ 1\times10^{-3}$ &$ 5\times10^{-3}$ 	&$ 9\times10^{-3}$ 	&$ 8\times10^{-3}$   &$ 2\times10^{-2}$    \\
\hline $\Gamma_{\eta_{c}\rightarrow f_0(1500) \eta}$  &$ 2\times10^{-2}$ 	&$ 4\times10^{-4}$  &$ 8\times10^{-3}$ 	&$ 1\times10^{-3}$ 	&$ 4\times10^{-4}$  \\
\hline $\Gamma_{\eta_{c}\rightarrow f_0(1710) \eta}$  &$ 2\times10^{-4}$&$ 1\times10^{-2}$  	&$4\times10^{-3}$ 	&$ 1\times10^{-2}$   	&$1\times10^{-2}$ 	 \\
\hline $\Gamma_{\eta_{c}\rightarrow f_0(1370) \eta'}$ &$ 2\times10^{-1}$ 	&$ 2\times10^{-1}$  	&$ 2\times10^{-1}$ 	&$ 2\times10^{-1}$   	&$ 4\times10^{-1}$   	 \\
\hline $\Gamma_{\eta_{c}\rightarrow f_0(1500) \eta'}$ &$ 1\times10^{-1}$ 	&$ 1\times10^{-2}$ 	&$ 1\times10^{-5}$ &$ 5\times10^{-2}$   	&$ 3\times10^{-2}$    \\
\hline $\Gamma_{\eta_{c}\rightarrow f_0(1710) \eta'}$ &$ 4\times10^{-3}$ &$ 4\times10^{-2}$  	&$ 5\times10^{-2}$ 	&$ 6\times10^{-3}$   &$ 9\times10^{-2}$ 	 \\
\hline
\end{tabular}\\
\caption{The partial decay widths of $\eta_{c}$ into scalar isoscalar states in units of MeV.}\label{eta2}
\end{table}

We now examine the decay of \(\eta _{c}\) into a pseudoscalar glueball G̃, which proceeds via the channel \(\eta_c \rightarrow \pi\pi\widetilde{G}\). The partial decay width \(\Gamma _{\eta _{c}\rightarrow \pi \pi \widetilde{G}}\) depends on the coupling constant \(c_{\widetilde{G}\Phi }\), determined by the relation
\begin{equation} c_{\widetilde{G}\Phi}=\frac{\sqrt{2}\,c_{\widetilde{G}\Phi(N_f=3)}}{\phi_C}\,,\label{cGphi} 
\end{equation}

where \(c_{\widetilde{G}\Phi(N_f=3)} = 4.48 \pm 0.46\) was extracted in Ref.~\cite{Eshraim:2012jv} from the decays of the pseudoscalar glueball into scalar and pseudoscalar mesons \cite{Eshraim:2012jv,Eshraim:2012rb,Eshraim:2012whl, Eshraim:2012ju, Eshraim:2014gya}. This yields \(c_{\widetilde{G}\Phi} = 0.036\) in the present four-flavor framework. Evaluating the decay width also requires specifying the pseudoscalar glueball mass. Accordingly, we consider two mass scenarios: \(m_{\widetilde{G}} = 2.6\text{ GeV}\) \cite{Eshraim:2016mds}, as predicted by lattice QCD, and a slightly lower mass of \(m_{\widetilde{G}} = 2.37\text{ GeV}\), corresponding to identifying the pseudoscalar glueball with the X(2370) resonance, which are used in our investigations for the pseudoscalar glueballs as seen in Refs. \cite{Eshraim:2012jv, Eshraim:2019sgr}. We obtain
\begin{align} 
&\Gamma_{\eta_c\rightarrow \pi\pi\widetilde{G}(2600)} = 0.124\text{ MeV}\,,\nonumber \\
&\Gamma_{\eta_c\rightarrow \pi\pi\widetilde{G}(2370)} = 0.160\text{ MeV}\,, \label{etadpg}, 
\end{align}
demonstrating only a moderate sensitivity of the decay width to the glueball mass. These predictions are motivated by a broader interplay between the ground-state pseudoscalar charmonium \(\eta _{c}\) and the pseudoscalar glueball \(\widetilde{G}\), which has been supported by several lattice QCD and phenomenological studies. In particular, \(N_f = 2\) lattice QCD calculations \cite{Zhang:2021xvl} and phenomenological \(\eta\text{--}\eta'\text{--}G\text{--}\eta_c\) tetramixing analyses \cite{Tsai:2011dp} both indicate a small but finite pseudoscalar glueball admixture in the physical \(\eta _{c}\) state. Conversely, charmonium decays provide a direct dynamical probe of the pseudoscalar glueball sector. While radiative \(J/\psi\) decays have been extensively studied both on the lattice \cite{Chen:2026lki} and by the BESIII Collaboration which observed the \(X(2370)\) resonance and established its \(J^{PC} = 0^{-+}\) quantum numbers \cite{BESIII:2010gmv,BESIII:2023wfi}, making it a prime pseudoscalar glueball candidate while our results in Eq.\ (\ref{etadpg}) highlight the hadronic transition \(\eta_c \rightarrow \pi\pi\widetilde{G}\) as a complementary channel for experimental searches.

\section{Summary and outlook}
\label{sec:conclusions}
In this work, we used the extended linear sigma model to investigate the OZI-suppressed decays of the pseudoscalar charmonium state \(\eta _{c}\). We computed two- and three-body decays into scalar and pseudoscalar mesons. Moreover, we studied the decay of \(\eta _{c}\) into a pseudoscalar glueball via the channel \(\eta_c \rightarrow \pi\pi\widetilde{G}\). We calculated this decay width under two scenarios for the pseudoscalar glueball mass: \(2.6\text{ GeV}\), as predicted by lattice QCD in the quenched approximation, and \(2.37\text{ GeV}\), corresponding to the mass of the \(X(2370)\) resonance measured by the BESIII experiment. These results provide valuable guidance for experimentalists searching for the pseudoscalar glueball through this channel. The model performed remarkably well in studying the decays of open- and hidden-charm mesons in Refs.~\cite{Eshraim:2018jkt, Eshraim:2014eka}, allowing us to make robust predictions for unmeasured channels. This includes investigating decays of \(\eta _{c}\) into isoscalar-scalar states, which likely carry scalar glueball admixtures. Probing these glueball admixtures and discriminating among different mixing scenarios will require further theoretical refinements alongside targeted measurements at facilities such as BESIII, Belle II, and LHCb.

\section*{Acknowledgements}
I thank my collaborator C. S. Fischer for useful discussions.

\bibliographystyle{QCDEX2026}
\bibliography{QCDEX2026}

@article{Voloshin:2007dx,
  author = "Voloshin, M. B.",
  title = "{Charmonium}",
  journal = "Prog. Part. Nucl. Phys.",
  volume = "61",
  pages = "455--511",
  year = "2008",
  eprint = "hep-ph/0609011",
  archivePrefix = "arXiv"
}

@article{Brambilla:2010cs,
  author = "Brambilla, N. and others",
  title = "{Heavy Quarkonium: Progress, Puzzles, and Opportunities}",
  journal = "Eur. Phys. J. C",
  volume = "71",
  pages = "1534",
  year = "2011",
  eprint = "1010.5827",
  archivePrefix = "arXiv"
}

@article{Novikov:1977dq,
    author = "Novikov, V. A. and Okun, L. B. and Shifman, Mikhail A. and Vainshtein, A. I. and Voloshin, M. B. and Zakharov, Valentin I.",
    title = "{Charmonium and Gluons: Basic Experimental Facts and Theoretical Introduction}",
    journal = "Phys. Rept.",
    volume = "41",
    pages = "1--133",
    year = "1978"
}

@article{Morningstar:1999rf,
    author = "Morningstar, Colin J. and Peardon, Mike J.",
    title = "{The Glueball spectrum from an anisotropic lattice study}",
    eprint = "hep-lat/9901004",
    archivePrefix = "arXiv",
    reportNumber = "UCSD-PTH-98-36, HLRZ-1998-62",
    doi = "10.1103/PhysRevD.60.034509",
    journal = "Phys. Rev. D",
    volume = "60",
    pages = "034509",
    year = "1999"
}

@article{Chen:2005mg,
    author = "Chen, Y. and others",
    title = "{Glueball spectrum and matrix elements on anisotropic lattices}",
    eprint = "hep-lat/0510074",
    archivePrefix = "arXiv",
    reportNumber = "UK-05-09, BIHEP-TH-05-15, JLAB-THY-05-456",
    doi = "10.1103/PhysRevD.73.014516",
    journal = "Phys. Rev. D",
    volume = "73",
    pages = "014516",
    year = "2006"
}

@article{Parganlija:2012fy,
    author = "Parganlija, Denis and Kovacs, Peter and Wolf, Gyorgy and Giacosa, Francesco and Rischke, Dirk H.",
    title = "{Meson vacuum phenomenology in a three-flavor linear sigma model with (axial-)vector mesons}",
    eprint = "1208.0585",
    archivePrefix = "arXiv",
    primaryClass = "hep-ph",
    doi = "10.1103/PhysRevD.87.014011",
    journal = "Phys. Rev. D",
    volume = "87",
    number = "1",
    pages = "014011",
    year = "2013"
}

@article{Eshraim:2018jkt,
    author = "Eshraim, Walaa I. and Fischer, Christian S.",
    title = "{Hadronic decays of the (pseudo-)scalar charmonium states $\eta_{c}$ and $\chi_{c0}$ in the extended Linear Sigma Model}",
    eprint = "1802.05855",
    archivePrefix = "arXiv",
    primaryClass = "hep-ph",
    doi = "10.1140/epja/i2018-12569-3",
    journal = "Eur. Phys. J. A",
    volume = "54",
    number = "8",
    pages = "139",
    year = "2018"
}

@article{Eshraim:2021hab,
    author = "Eshraim, Walaa I.",
    title = "{Decay of the scalar charmonium state $\chi_{c0}(IP)$ in the extended Linear Sigma Model}",
    doi = "10.22323/1.385.0056",
    journal = "PoS",
    volume = "CHARM2020",
    pages = "056",
    year = "2021"
}

@article{Eshraim:2020ucw,
    author = "Eshraim, Walaa I. and Fischer, Christian S. and Giacosa, Francesco and Parganlija, Denis",
    title = "{Hybrid phenomenology in a chiral approach}",
    eprint = "2001.06106",
    archivePrefix = "arXiv",
    primaryClass = "hep-ph",
    doi = "10.1140/epjp/s13360-020-00900-z",
    journal = "Eur. Phys. J. Plus",
    volume = "135",
    number = "12",
    pages = "945",
    year = "2020"
}

@article{Eshraim:2022fri,
    author = "Eshraim, Walaa I.",
    title = "{Masses of vector and pseudovector hybrid mesons in a chiral symmetric model}",
    eprint = "2203.07800",
    archivePrefix = "arXiv",
    primaryClass = "hep-ph",
    doi = "10.21468/SciPostPhysProc.6.014",
    journal = "SciPost Phys. Proc.",
    volume = "6",
    pages = "014",
    year = "2022"
}

@article{Eshraim:2019sgr,
    author = "Eshraim, Walaa I.",
    title = "{Decay of the pseudoscalar glueball and its first excited state into scalar and pseudoscalar mesons and their first excited states}",
    eprint = "1902.11148",
    archivePrefix = "arXiv",
    primaryClass = "hep-ph",
    doi = "10.1103/PhysRevD.100.096007",
    journal = "Phys. Rev. D",
    volume = "100",
    number = "9",
    pages = "096007",
    year = "2019"
}

@article{Eshraim:2024sym,
    author = "Eshraim, W. I.",
    title = "{Branching Ratios of the Pseudoscalar Glueball and Its First Excited State}",
    doi = "10.5506/APhysPolBSupp.17.6-A4",
    journal = "Acta Phys. Polon. Supp.",
    volume = "17",
    number = "6",
    pages = "6-A4",
    year = "2024"
}

@article{Eshraim:2013exr,
    author = "Eshraim, Walaa I.",
    title = "{Masses of light and heavy mesons in a $U(4)_r \times U(4)_l$ linear sigma model}",
    eprint = "1401.3260",
    archivePrefix = "arXiv",
    primaryClass = "hep-ph",
    doi = "10.22323/1.193.0049",
    journal = "PoS",
    volume = "QCD-TNT-III",
    pages = "049",
    year = "2013"
}

@article{Eshraim:2014vfa,
    author = "Eshraim, Walaa I. and Giacosa, Francesco",
    editor = {Wro{\'n}ska, A. and Guaraldo, C. and Magiera, A. and Str{\"o}her, H.},
    title = "{Decays of open charmed mesons in the extended Linear Sigma Model}",
    eprint = "1409.5082",
    archivePrefix = "arXiv",
    primaryClass = "hep-ph",
    doi = "10.1051/epjconf/20148105009",
    journal = "EPJ Web Conf.",
    volume = "81",
    pages = "05009",
    year = "2014"
}

@article{Eshraim:2014eka,
    author = "Eshraim, Walaa I. and Giacosa, Francesco and Rischke, Dirk H.",
    title = "{Phenomenology of charmed mesons in the extended Linear Sigma Model}",
    eprint = "1405.5861",
    archivePrefix = "arXiv",
    primaryClass = "hep-ph",
    doi = "10.1140/epja/i2015-15112-2",
    journal = "Eur. Phys. J. A",
    volume = "51",
    number = "9",
    pages = "112",
    year = "2015"
}

@phdthesis{Eshraim:2015cia,
    author = "Eshraim, Walaa I.",
    title = "{Phenomenology of a pseudoscalar glueball and charmed mesons}",
    eprint = "1509.09117",
    archivePrefix = "arXiv",
    primaryClass = "hep-ph",
    school = {Goethe Universit{\"a}t Frankfurt am Main, Frankfurt U.},
    year = "2022"
}

@article{Janowski:2014ppa,
    author = "Janowski, Stanislaus and Giacosa, Francesco and Rischke, Dirk H.",
    title = "{Is f0(1710) a glueball?}",
    eprint = "1408.4921",
    archivePrefix = "arXiv",
    primaryClass = "hep-ph",
    doi = "10.1103/PhysRevD.90.114005",
    journal = "Phys. Rev. D",
    volume = "90",
    number = "11",
    pages = "114005",
    year = "2014"
}

@article{Close:2005vf,
    author = "Close, Frank E. and Zhao, Qiang",
    title = "{Production of f0(1710), f0(1500), and f0(1370) in j/psi hadronic decays}",
    eprint = "hep-ph/0504043",
    archivePrefix = "arXiv",
    doi = "10.1103/PhysRevD.71.094022",
    journal = "Phys. Rev. D",
    volume = "71",
    pages = "094022",
    year = "2005"
}

@article{Zhao:2007ze,
    author = "Zhao, Qiang",
    title = "{chi(c0,2) decay into light meson pairs and its implication of the scalar meson structures}",
    eprint = "0705.0101",
    archivePrefix = "arXiv",
    primaryClass = "hep-ph",
    doi = "10.1016/j.physletb.2007.10.062",
    journal = "Phys. Lett. B",
    volume = "659",
    pages = "221--227",
    year = "2008"
}

@article{Eshraim:2012jv,
    author = "Eshraim, Walaa I. and Janowski, Stanislaus and Giacosa, Francesco and Rischke, Dirk H.",
    title = "{Decay of the pseudoscalar glueball into scalar and pseudoscalar mesons}",
    eprint = "1208.6474",
    archivePrefix = "arXiv",
    primaryClass = "hep-ph",
    doi = "10.1103/PhysRevD.87.054036",
    journal = "Phys. Rev. D",
    volume = "87",
    number = "5",
    pages = "054036",
    year = "2013"
}

@article{Eshraim:2012rb,
    author = "Eshraim, Walaa. I. and Janowski, Stanislaus and Peters, Antje and Neuschwander, Klaus and Giacosa, Francesco",
    editor = "Bicudo, Pedro and Giacosa, Francesco and Kabana, Sonja and Malek, Magdalena",
    title = "{Interaction of the pseudoscalar glueball with (pseudo)scalar mesons and nucleons}",
    eprint = "1209.3976",
    archivePrefix = "arXiv",
    primaryClass = "hep-ph",
    doi = "10.5506/APhysPolBSupp.5.1101",
    journal = "Acta Phys. Polon. Supp.",
    volume = "5",
    pages = "1101--1108",
    year = "2012"
}

@article{Eshraim:2012whl,
    author = "Eshraim, Walaa I. and Janowski, Stanislaus",
    editor = "Berwein, Matthias and Brambilla, Nora and Paul, Stephan",
    title = "{Branching ratios of the pseudoscalar glueball with a mass of 2.6 GeV}",
    eprint = "1301.3345",
    archivePrefix = "arXiv",
    primaryClass = "hep-ph",
    doi = "10.22323/1.171.0118",
    journal = "PoS",
    volume = "ConfinementX",
    pages = "118",
    year = "2012"
}

@article{Eshraim:2012ju,
    author = "Eshraim, Walaa I. and Janowski, Stanislaus",
    editor = "Arcones, Almudena and Bleicher, Marcus and Fritsch, Miriam and Galatyuk, Tetyana and Nicmorus, Diana and Petersen, Hannah and Ratti, Claudia and Laura, Tolos",
    title = "{Phenomenology of the pseudoscalar glueball with a mass of 2.6 GeV}",
    eprint = "1211.7323",
    archivePrefix = "arXiv",
    primaryClass = "hep-ph",
    doi = "10.1088/1742-6596/426/1/012018",
    journal = "J. Phys. Conf. Ser.",
    volume = "426",
    pages = "012018",
    year = "2013"
}

@article{Eshraim:2014gya,
    author = "Eshraim, Walaa I.",
    editor = "Bravina, L. and Foka, Y. and Kabana, S.",
    title = "{A pseudoscalar glueball and charmed mesons in the extended Linear Sigma Model}",
    eprint = "1411.2218",
    archivePrefix = "arXiv",
    primaryClass = "hep-ph",
    doi = "10.1051/epjconf/20159504018",
    journal = "EPJ Web Conf.",
    volume = "95",
    pages = "04018",
    year = "2015"
}

@article{Eshraim:2016mds,
    author = "Eshraim, Walaa I. and Schramm, Stefan",
    title = "{Decay modes of the excited pseudoscalar glueball}",
    eprint = "1606.02207",
    archivePrefix = "arXiv",
    primaryClass = "hep-ph",
    doi = "10.1103/PhysRevD.95.014028",
    journal = "Phys. Rev. D",
    volume = "95",
    number = "1",
    pages = "014028",
    year = "2017"
}

@article{Zhang:2021xvl,
    author = "Zhang, Renqiang and Sun, Wei and Chen, Ying and Gong, Ming and Gui, Long-Cheng and Liu, Zhaofeng",
    title = "{The glueball content of {\ensuremath{\eta}}c}",
    eprint = "2107.12749",
    archivePrefix = "arXiv",
    primaryClass = "hep-lat",
    doi = "10.1016/j.physletb.2022.136960",
    journal = "Phys. Lett. B",
    volume = "827",
    pages = "136960",
    year = "2022"
}

@article{Tsai:2011dp,
    author = "Tsai, Yu-Dai and Li, Hsiang-nan and Zhao, Qiang",
    title = "{$\eta_c$ mixing effects on charmonium and $B$ meson decays}",
    eprint = "1110.6235",
    archivePrefix = "arXiv",
    primaryClass = "hep-ph",
    doi = "10.1103/PhysRevD.85.034002",
    journal = "Phys. Rev. D",
    volume = "85",
    pages = "034002",
    year = "2012"
}

@article{Chen:2026lki,
    author = "Chen, Ying and Gui, Long-Cheng and Li, Geng and Sun, Wei",
    title = "{Production rate of the glueball-like X(2370) in J/{\ensuremath{\psi}} radiative decay*}",
    eprint = "2605.01757",
    archivePrefix = "arXiv",
    primaryClass = "hep-ph",
    doi = "10.1088/1674-1137/aeaa0f",
    journal = "Chin. Phys. C",
    volume = "51",
    number = "1",
    pages = "011001",
    year = "2027"
}

@article{BESIII:2010gmv,
    author = "Ablikim, M. and others",
    collaboration = "BESIII",
    title = "{Confirmation of the $X(1835)$ and observation of the resonances $X(2120)$ and $X(2370)$ in $J/\psi\to \gamma \pi^+\pi^-\eta^\prime$}",
    eprint = "1012.3510",
    archivePrefix = "arXiv",
    primaryClass = "hep-ex",
    doi = "10.1103/PhysRevLett.106.072002",
    journal = "Phys. Rev. Lett.",
    volume = "106",
    pages = "072002",
    year = "2011"
}

@article{BESIII:2023wfi,
    author = "Ablikim, Medina and others",
    collaboration = "BESIII",
    title = "{Determination of Spin-Parity Quantum Numbers of X(2370) as 0-+ from J/{\ensuremath{\psi}}{\textrightarrow}{\ensuremath{\gamma}}KS0KS0{\ensuremath{\eta}}'}",
    eprint = "2312.05324",
    archivePrefix = "arXiv",
    primaryClass = "hep-ex",
    doi = "10.1103/PhysRevLett.132.181901",
    journal = "Phys. Rev. Lett.",
    volume = "132",
    number = "18",
    pages = "181901",
    year = "2024"
}

@article{Eshraim:2020zrs,
    author = "Eshraim, Walaa I.",
    title = "{Decay of the pseudoscalar glueball into vector, axial-vector, scalar and pseudoscalar mesons}",
    eprint = "2005.11321",
    archivePrefix = "arXiv",
    primaryClass = "hep-ph",
    doi = "10.1140/epjc/s10052-023-11381-6",
    journal = "Eur. Phys. J. C",
    volume = "83",
    number = "3",
    pages = "262",
    year = "2023"
}

\end{document}